\documentclass[journal,comsoc]{IEEEtran}
\usepackage{amsmath}
\usepackage[cmintegrals]{newtxmath}
\usepackage{cite}
\usepackage{url}
\usepackage{graphicx}
\usepackage{booktabs}
\usepackage{microtype}
\usepackage{stfloats}
\usepackage{xcolor}
\usepackage{algorithm}
\usepackage{algpseudocode}
\newtheorem{proposition}{Proposition}

\title{RainScout: Rain-Aware Satellite Selection for LEO Networks}
\author{Haofan Dong,~\IEEEmembership{Student Member,~IEEE},
Umut Kahveci,
Houtianfu Wang,~\IEEEmembership{Student Member,~IEEE},
Hanlin Cai,~\IEEEmembership{Student Member,~IEEE},
O. Tansel Baydas,~\IEEEmembership{Student Member,~IEEE},
and~Ozgur B. Akan,~\IEEEmembership{Fellow,~IEEE}%
\thanks{Haofan Dong, Houtianfu Wang, Hanlin Cai, O. Tansel Baydas and Ozgur B. Akan are with the Centre for neXt Communications (CXC), Department of Engineering, University of Cambridge, Cambridge CB3 0FA, UK (e-mail: hd489@cam.ac.uk; hw680@cam.ac.uk; hc663@cam.ac.uk; otb26@cam.ac.uk; oba21@cam.ac.uk).}%
\thanks{Umut Kahveci is with the Department of Electrical and Electronics Engineering, Bilkent University, 06800 Ankara, T\"{u}rkiye (e-mail: umut.kahveci@ug.bilkent.edu.tr).}%
\thanks{Ozgur B. Akan is also with the Centre for neXt Communications (CXC), College of Engineering, Ko\c{c} University, 34450 Istanbul, T\"{u}rkiye.}}

\begin{document}
\maketitle

\begin{abstract}
A low Earth orbit (LEO) terminal can avoid a rain outage if it finds a usable satellite before its serving link fails. We propose RainScout, which uses routine signal and outage reports from other terminals to select a satellite and decide whether to measure an alternative. An outage gives a lower bound on signal loss relative to the historical link budget. We show that the value of a report for selection depends on how differently the candidate paths respond to it. Under joint Gaussianity, when all mean margins are at the decoding threshold, the sign of a measurement innovation gives the same selection gain as its exact value. In radar-driven Ka-band simulations, retaining outage bounds in simple kriging improves availability during convective rain more than replacing kriging with a rain field estimator. The benefit of sharing shrinks when nearby paths fade less often together. In a test with operator preference and slow access, a tuned threshold delivers more service when requests are unrestricted. Under a common limit per slot, RainScout delivers more service with fewer readings.

\end{abstract}

\begin{IEEEkeywords}
Low earth orbit satellites, satellite communications, handover, rain attenuation, radio access networks.
\end{IEEEkeywords}

\section{Introduction}
\label{sec:introduction}

\begin{figure*}[!t]
 \centering
 \includegraphics[width=\textwidth]{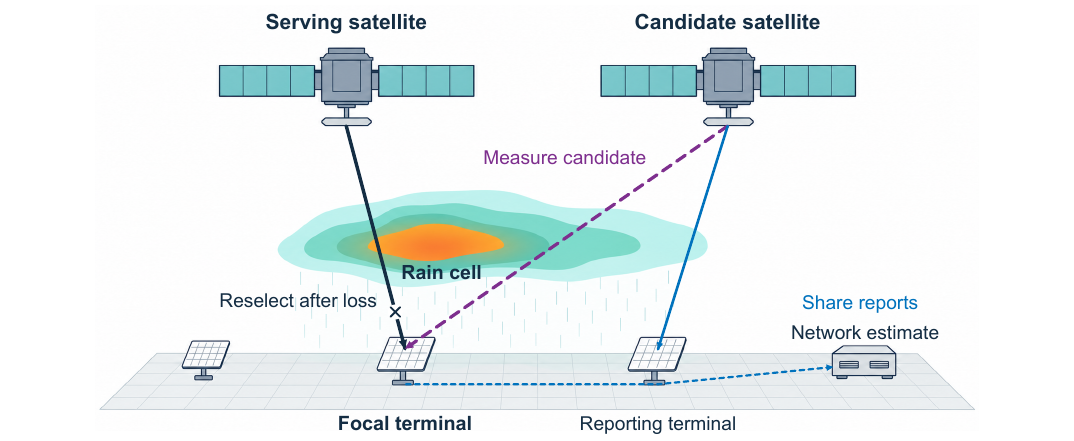}
 \caption{Satellite selection during a rain fade. A terminal can reselect after link loss or measure a candidate directly. The network can screen candidate links using shared serving-link reports.}
 \label{fig:scene}
\end{figure*}

A terminal in a low Earth orbit (LEO) network can see several satellites at once. In convective rain, two downlinks to the same terminal may cross different parts of a rain cell~\cite{panagopoulos2004propagation}. A candidate link can therefore remain usable while the serving link fades (Fig.~\ref{fig:scene}). The network can preserve more service if it identifies that candidate before the serving link fails.

Elevation and load rankings describe geometry and resources. The terminal's own signal describes the path already in use. A terminal can reselect after a failure~\cite{ts38331,kataria2026obstructed}, or measure candidate paths through receive gaps that also occupy satellite beam time~\cite{ts38133}. Leyva-Mayorga \emph{et al.} use dedicated anchor pilots for joint association and allocation~\cite{leyva}. Kato uses reported mean rain attenuation to trigger a group handover~\cite{kato2004handover}. These approaches leave open how a network can use routine reports to judge individual candidate paths before a fade reaches the serving link.

A shared report has two limitations. First, the weakest signals disappear below the decoding threshold. Omitting these observations leaves the largest losses poorly represented just when a handover is most urgent. Second, a terminal measures the satellite that it selected in the previous slot. Each policy therefore changes the set of paths the network observes in subsequent slots.

A direct measurement can resolve uncertainty about a candidate, but it interrupts reception and occupies a beam that serves other terminals. Preventing a slow reselection can justify this cost. How much of the available path diversity can routine reports recover? When should the network spend extra time measuring a candidate?

A report can reveal a deep fade on every candidate without changing their order. Conversely, an outage alone can identify the better path. This distinction between estimation and selection guides our three contributions.
\begin{itemize}
\item We propose RainScout, which selects satellites from shared signal levels and outage bounds and decides when to measure an alternative. At 5~s access, sharing raises availability during convective rain by 3.26 percentage points (pp) over clear-sky selection. Simple kriging with outage bounds retains most of this gain.
\item We derive the reception gain from differences in how candidates respond to a report. For two symmetric paths on a dense grid, the gap to the limiting gain falls as the inverse cube root of report density. We identify when a binary report suffices.
\item We value measurements in seconds of service and show why a pair can pay even when neither reading pays alone. We compare short batches with exhaustive search. With operator preference, 100 terminals, 5~s access and a network limit of 20 requests per slot, the rule gains 1.45~s per terminal-hour over a tuned threshold with a quarter fewer readings.

\end{itemize}

\subsection{Related Work}
\label{sec:related}

\paragraph{Rain and path diversity}
Site and orbital diversity depend on fade margin and the different rain volumes crossed by alternative links~\cite{moraitis,luini2019site}. ITU-R models intersite correlation and single-path dynamics~\cite{p618,p1623_a10}. Joint fading models extend to moving slant paths~\cite{kourogiorgas2018spacetime}. Here the network needs to infer which of several simultaneous paths to the same terminal can support reception.

\paragraph{Communication links as sensors}
Microwave backhaul links map rainfall~\cite{messer2006rain,overeem2013rain} and satellite downlinks sense rain along slant paths~\cite{angeloni2024rain}. OpenSat4Weather pairs Ku-band links with radar and gauges~\cite{nebuloni2026opensat,dong2026kuband}. For LEO, rain-rate bounds guide pilot allocation~\cite{dong_rain}. Starlink measurements have been paired with weather~\cite{laniewski2024wetlinks}, and nearby terminals' traces help predict throughput~\cite{chi2026gnomon}. Qiao \emph{et al.} use radar and satellite data to generate attenuation fields for power allocation~\cite{qiao2026pgstd}. For selection, an estimate can be useful even when the absolute loss is uncertain. The network needs to distinguish candidate margins close to the decoding threshold.

\paragraph{Satellite selection}
Starlink reassigns terminals at slot boundaries~\cite{tanveer,mohan}. Handover policies exploit orbital motion~\cite{mcbain2025handover}, conditional triggers~\cite{juan2022handover} and standardized measurements~\cite{ts38300,ts38331,ts38133}. Kim \emph{et al.} constrain interference to a primary constellation~\cite{kim2026selection}. Other designs use dual connectivity~\cite{han2025softhandover}, balance load and interference~\cite{a8_dou_matchmaker}, rank links under rain~\cite{a8_aldubaikhy_handover} or predict ionospheric effects~\cite{wang2026riskaware}. Feeder links exploit gateway diversity and predicted fades~\cite{kyrgiazos2014gateway,gharanjik2013gateway}.

\paragraph{Acquiring information}
Leyva-Mayorga \emph{et al.} reserve anchor pilots for joint association and allocation~\cite{leyva,leyva_distributed}. Channel probing trades information against time~\cite{changliu}. A scan after loss can restore service in the same slot. A scheduled measurement reaches the next selection decision with a delay. We use the knowledge gradient~\cite{frazier2008kg,frazier2009correlated} to decide which paths still merit a measurement after routine reporting.

\begin{figure}[!t]
 \centering
 \includegraphics[width=\columnwidth]{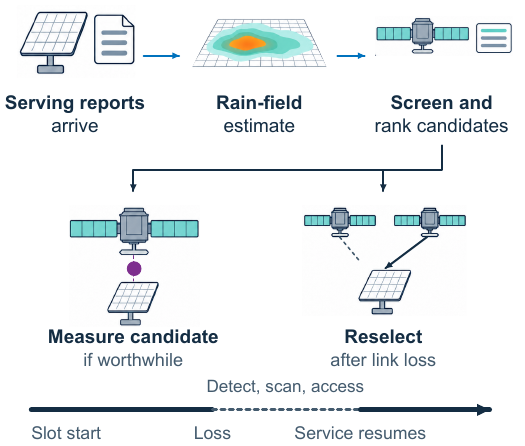}
 \caption{Information flow within one slot. New reports and measurements reach the network estimate after \(d\) slots.}
 \label{fig:information-flow}
\end{figure}

\section{System Model}
\label{sec:system}

\subsection{Geometry and Link Quality}

A low Earth orbit constellation serves fixed terminals with one radio-frequency (RF) chain and one serving satellite each. Satellite positions follow the Simplified General Perturbations 4 model (SGP4) from two-line elements~\cite{vallado}. Let \(\mathcal C_i(t)\) be the eligible satellites of terminal \(i\) in decision slot \(t\), whose duration is \(T\). Eligibility follows a minimum elevation, a \(15^\circ\) panel tilt, a \(75^\circ\) scan limit about the panel normal and a \(4^\circ\) exclusion around the modeled geostationary arc.

The ratio of symbol energy to noise spectral density \(E_s/N_0\) in decibels at terminal \(i\) from satellite \(j\) at time \(s\) is
\begin{equation}
 E_{ij}(s) = B_{ij}(s)-A_{ij}(s)-A_i^{\rm wet}(s)+X_i(s)+S_{ij}(s),
 \label{eq:link}
\end{equation}
where \(B_{ij}\) is the clear-sky link budget, \(A_{ij}\) is the slant-path rain attenuation, \(A_i^{\rm wet}\) is the loss due to water on the terminal antenna, \(X_i\) is the terminal gain with its slow drift, and \(S_{ij}\) is tropospheric scintillation. The budget includes the zenith reference, range and scan losses and a fixed satellite offset. The budget uses the clear-sky noise temperature. Section~\ref{sec:propagation} describes how radar rain fields give \(A_{ij}\). The link is available in a second when \(E_{ij}\) exceeds the reception threshold \(\gamma\) of the lowest-rate mode and no recovery or switching interval is in progress.

The receiver uses the normal-frame modes on the rate--sensitivity frontier of the DVB-S2 Extensions (DVB-S2X) table~\cite{dvbs2x}. Each second's adaptive coding and modulation (ACM) mode sets the rate. The receiver updates it with a 0.75 dB margin and adds 0.35 dB for an upward switch.

\subsection{Selection, Reselection and Measurement Cost}

At each slot boundary the network assigns a satellite to every terminal (Fig.~\ref{fig:information-flow}). Scheduled changes are instantaneous. The default ranking uses the mid-slot clear-sky budget. The operator score \(U_{ij}\) combines elevation, azimuth, launch year, sunlit state, a satellite offset and a Gumbel draw to reproduce reported Starlink statistics~\cite{tanveer,mohan}. Elevation ranking favors the highest satellite. Load-aware ranking assigns lower-margin terminals first by predicted spectral efficiency divided by one plus the current beam load. With either clear-sky or operator ranking, proactive measurements use \(U_{ij}/\kappa_U-\widehat A_{ij}\), where \(\widehat A_{ij}\) is predicted attenuation. We set \(\kappa_U\) to the ratio of the elevation slopes of the operator score and the clear-sky budget at \(45^\circ\) elevation along the panel tilt.

\label{sec:reselection}

A terminal declares loss \(\tau_{\rm d}\) after the first one-second sample below \(\gamma\). At link loss the terminal scans up to \(K_{\rm r}\) alternatives that fit in the slot. With clear-sky ranking it scans in decreasing order of margin and takes the highest-margin link with a usable reading. With operator preference it scans in decreasing order of predicted utility and takes the strongest usable reading. The switch starts after the last scan. Standard reselection allows one switch per slot, with access time \(\tau_{\rm a}\) or recovery on the same link if the scan fails. The total time lost to one reselection is
\begin{equation}
 \tau=\tau_{\rm d}+\tau_{\rm s}+\tau_{\rm a},
 \label{eq:reselection-time}
\end{equation}
where \(\tau_{\rm s}\) is the scan duration. Configurable failure and re-establishment timers span seconds~\cite{ts38331}, whereas prepared handover test cases use interruptions of 50--140~ms~\cite{r4_2410433}. We set \(\tau_{\rm d}=0\) for the access sweep.

Fast repeated reselection uses \(\tau_{\rm d}=0.2\)~s. The terminal prepares up to three eligible alternatives at the start of the slot using the policy's ranking. At slot start and during scans, it gives a satellite lower priority for 184~s after its serving link fails (Section~\ref{sec:regimes}). Within each priority group it scans prepared targets first and selects the first usable link. It can reselect after access completes.

\begin{table}[!t]
\centering\scriptsize
\caption{Link, selection and estimator parameters}
\label{tab:parameters}
\setlength{\tabcolsep}{1.4pt}
\begin{tabular}{@{}llll@{}}
\toprule
\multicolumn{2}{@{}l}{Link and selection} & \multicolumn{2}{l}{Reselection and measurements} \\
\midrule
Carrier & 20 GHz & Scan cap \(K_{\rm r}\) & 16 in 1.21 s \\
Zenith reference \(E_s/N_0\) & 12 dB & Access \(\tau_{\rm a}\) & 0.25--8 s \\
Threshold \(\gamma\) & \(-2.85\) dB & Recovery & 5 s \\
Wet-antenna loss & at most 4 dB & Receive gap & 5.5 ms \\
Detection \(\tau_{\rm d}\) & 0 s & Rule shortlist & 8 candidates \\
\addlinespace
Slot \(T\) & 15 s & Beam time \(\tau_{\rm beam}\) & 0.5 ms \\
Cutoff \(p^\star\) & 0.99 & Threshold \(\eta\), cap \(K_{\rm m}\) & 8 dB, 16 \\
Report delay \(d\) & 1 slot & Rule multiplier \(k_{\rm scr}\) & 2 \\
 & & Value tolerance & \(10^{-8}\) s \\
\addlinespace
Symbol rate & 40 Msymbol/s & Report noise & 0.35 dB, 0.25 dB step \\
Prior \(\ell\), \(\zeta\) & 10.7 km, 0.33 & Minimum elevation & \(25^\circ\) \\
\midrule
\multicolumn{4}{@{}l}{Field estimator} \\
Grid & \(144\times144\) cells & Cell width & 1 km \\
Ray step & 125 m & Prior decay & \(\phi^{0.44}\) \\
Solve tolerance, cap & 0.018, 1,024 & \(\phi\), Oklahoma City & 0.937 \\
\(\phi\), Miami & 0.967 & \(\phi\), Wichita & 0.952 \\
\bottomrule
\end{tabular}
\par\smallskip
\begin{tabular}{@{}p{.215\columnwidth}p{.225\columnwidth}p{.235\columnwidth}p{.278\columnwidth}@{}}
\toprule
\multicolumn{4}{@{}l}{Event sampling and geometry} \\
Development & 19, 2022--2025 & Test events & 12, 2025--2026 \\
Half-hour windows & 210 dev., 144 test & Density sample & 19 windows, 10 events \\
Reference region & \(110\times110\) km & Terminals & 100 ref., 25--1,000 \\
Orbit epoch & 26 June 2026 & Mean candidates & 57 per terminal \\
Test \(\ell\) & 5.5--38 km & Test fade times & 72--285 s \\
\midrule
\multicolumn{4}{@{}l}{Measurement timing and shared beams} \\
Reception, period & 3.5 ms, 80 ms & Steering & 1 ms each way \\
Beam cell & \(0.25^\circ\times0.25^\circ\) & Active cells & 19 \\
\bottomrule
\end{tabular}
\par\smallskip\parbox{\columnwidth}{The density sample excludes the late September 2025 and April 2026 Miami storms.}
\end{table}

Measuring a candidate reference signal takes a gap \(\tau_{\rm g}=\tau_{\rm rx}+2\tau_{\rm st}\), including reception and steering each way (Table~\ref{tab:parameters}). The timing follows the non-terrestrial network pattern in frequency range 2 (FR2)~\cite{ts38133}. Let \(\mathcal G_i(t)\) contain the gap intervals of terminal \(i\) in slot \(t\). Let \(\mathcal U_{itb}\) contain the portions of second \(b\) in slot \(t\) when terminal \(i\) can decode and has completed access and recovery. A receive gap costs only the service it overlaps. The available fraction after receive gaps is
\begin{equation}
 \chi_{itb}^{\rm rx}=
 \frac{\left|\mathcal U_{itb}\setminus\bigcup_{g\in\mathcal G_i(t)}g\right|}{1\,\mathrm{s}}.
 \label{eq:service-occupancy}
\end{equation}
We charge each candidate reading, including a post-loss scan, to all terminals associated with its satellite at the end of the slot. For each second we sum the overlaps of that satellite's transmit intervals with the second and cap the resulting fraction \(\beta_{itb}\) at one. Net service is \(\chi_{itb}^{\rm av}=\max\{\chi_{itb}^{\rm rx}-\beta_{itb},0\}\). Section~\ref{sec:density} gives the break-even beam time.

\subsection{Service Metrics and Selection Objective}

Availability is the fraction of scored terminal-seconds with available service after all recovery, switching and gap intervals. Net rate is the spectral efficiency delivered per RF-available second, multiplied by \(\chi_{itb}^{\rm av}\) and the symbol rate. A mode that fails to decode delivers zero rate. For the rate with shared beams, terminals in the same cell served by one satellite split a carrier equally in time. Table~\ref{tab:parameters} gives the cell size and the maximum number of simultaneously illuminated cells. Above that cap, beam hopping scales each cell's share by the ratio of the cap to the cell count~\cite{leyva}. Beam sharing changes rate while the link threshold still determines availability. We report both over all terminal-seconds and over the convective subset, in which the terminal sees a surface rain rate of at least 1~mm/h classified as convective by the radar product. The convective subset isolates the deep, short fades, and the all-terminal value also counts the cost paid in dry and stratiform areas.

\label{sec:problem}

Based on geometry, budgets and arrived reports \(\mathcal I\), policy \(\pi\) chooses serving link \(j_i(t)\in\mathcal C_i(t)\) and a subset of the other candidates to measure. Scans and measurements share one RF chain. We seek to maximize
\begin{equation}
 \bar\chi(\pi)=\frac{1}{|\mathcal Z|}\sum_{(i,t,b)\in\mathcal Z}\mathbb E_\pi\big[\chi^{\rm av}_{itb}\big].
 \label{eq:problem}
\end{equation}
Here \(\mathcal Z\) contains the scored terminal-seconds. We approximate this objective by screening links for reliable reception and valuing measurements in seconds of service.

\subsection{Rain Field and Slant-Path Attenuation}
\label{sec:propagation}

We use NOAA Multi-Radar Multi-Sensor (MRMS) surface precipitation rate, precipitation type, and radar quality products~\cite{mrms}. Surface rates are on a $0.01^\circ$ grid with a two-minute cadence, interpolated linearly between valid frames; precipitation types serve for scoring.

Model freezing-level heights and radar bright-band products give the vertical boundaries of the precipitation layer~\cite{brightband}, with bright-band heights converted to heights above mean sea level by Copernicus surface elevations~\cite{copdem}. We center a 0.7 km layer on the latest estimated midpoint and apply a spatially correlated height perturbation fixed within each event. If a valid pair is unavailable, we add the $0.36$ km offset of the ITU-R rain height~\cite{p839} to the hourly model freezing level and take the result as the layer top. Without a model freezing level we use the climatological rain height of~\cite{p839}.

For band $f$, the ITU-R specific attenuation model gives $k_f R_{\rm rain}^{\alpha_f}$ in dB/km when $R_{\rm rain}$ is in mm/h~\cite{p838}. The simulation extends the surface rate vertically through the liquid and melting layers. For a ray $\mathcal L_{ij}$, let $\mathbf p(\xi)$ and $h(\xi)$ be its horizontal position and altitude at distance $\xi$ from the terminal. With lower and upper melting-layer boundaries $h_{\mathrm b}$ and $h_{\mathrm t}$, define
\begin{equation}
 \Upsilon_f(\mathbf p,h)=
 \begin{cases}
 1, & h<h_{\mathrm b}(\mathbf p),\\
 \upsilon_f, & h_{\mathrm b}(\mathbf p)\le h<h_{\mathrm t}(\mathbf p),\\
 0, & h\ge h_{\mathrm t}(\mathbf p).
 \end{cases}
\end{equation}
The melting-layer multiplier is $\upsilon_f=2$ at Ka band. The rain attenuation is
\begin{equation}
 A_{ij}=\int_{\mathcal L_{ij}} k_f R_{\rm rain}(\mathbf p(\xi))^{\alpha_f}
             \Upsilon_f(\mathbf p(\xi),h(\xi))\,\mathrm d\xi .
 \label{eq:atten}
\end{equation}
We use circular-polarization coefficients from~\cite{p838} and an Earth curvature correction, and interpolate the integral in time within each slot.

The wet-antenna loss in~\eqref{eq:link} follows local surface rainfall and decays after the surface rain weakens. Scintillation uses the ITU-R variance model with a regional climatological wet refractivity~\cite{p618,p453}.

\section{Information Sources and Estimation}
\label{sec:information}

\subsection{Shared Reports and the Rain Field Estimate}

At slot end, a terminal with a usable serving link reports the mean \(E_s/N_0\) with the noise and quantization in Table~\ref{tab:parameters} over its reception intervals on the final serving satellite. A valid link below \(\gamma\) at the last sample instead supplies an outage flag. We assume the network learns this status after \(d\) slots. A dedicated reading reaches the network if the terminal can report on its serving link at slot end. The terminal retains dedicated readings locally for up to six slots. At first use a routine report is about half a slot old on average. We time numerical reports at the service-weighted sample mean and outages at the last sample. A robust regression on the past 24~h with 12~h exponential weighting gives the historical budget \(B^{\rm hist}_{ij}\) from terminal, elevation and satellite effects. During an outage the total signal deficit relative to this budget exceeds \(B^{\rm hist}_{ij}-\gamma\). We infer rain loss through the residual model.

\label{sec:estimator}

The field estimator places \(u=R_{\rm rain}^{\alpha_f}\) on a horizontal grid and uses a vertical profile derived from training events. Row \(H_r\) integrates the bilinear field along the ray of report \(r\), weighted by the path length in each vertical layer, and a climatological offset \(\delta_r\) covers the parts of the ray outside the grid. The modeled attenuation is \(\widehat A_r=H_r u+\delta_r\). With \(A^{\rm obs}_r\) the historical budget minus the reported signal, \(\underline A_r\) the loss bound of an outage and \(\sigma_r\) the residual standard deviation, the negative log-likelihood of report \(r\) is
\begin{equation}
 \mathcal J_r(\widehat A_r)=
 \begin{cases}
  (\widehat A_r-A^{\rm obs}_r)^2/(2\sigma_r^2), & \text{numerical report},\\
  -\log\Phi\big((\widehat A_r-\underline A_r)/\sigma_r\big), & \text{outage},
 \end{cases}
 \label{eq:loss}
\end{equation}
where \(\Phi\) is the standard normal distribution function. Numerical reports give a linear minimum mean-square error (LMMSE) update before projection onto nonnegative fields. An outage enters through the curvature of \eqref{eq:loss} and the pseudo-observation \(\widehat A_r-\mathcal J'_r(\widehat A_r)/\mathcal J''_r(\widehat A_r)\).

For rays \(p,p'\) with grid weights \(H_{pg}\), let \(v_g\) be the current grid variance and \(b_p=\sum_g H_{pg}\sqrt{v_g}\). The covariance used for measurement planning is
\begin{equation}
 C_{pp'}=(1-\zeta)b_pb_{p'}e^{-\|z_p-z_{p'}\|/\ell}
 +\zeta\sum_g H_{pg}H_{p'g}v_g .
 \label{eq:prior}
\end{equation}
We fit the correlation length \(\ell\) between rain-height crossings \(z_p\) and the weight \(\zeta\) of shared grid support on development events. The residual update uses one-slot correlation \(\phi\). Wichita uses Oklahoma City's training statistics and the mean of the Oklahoma City and Miami development estimates for the one-slot correlation. Section~\ref{sec:regimes} models prediction aging with an effective fade time \(T_{\rm f}\), taken from the \(1/e\) crossing of the candidate-attenuation autocorrelation.

On the grid in Table~\ref{tab:parameters}, the estimator initializes the field at the training climatology and uses a covariance whose discrete cosine transform has a spectrum proportional to \((1+\ell^2\|\kappa\|^2)^{-3/2}\) plus a diagonal term. Here \(\kappa\) is the spatial frequency. The estimator processes batches by sample slot. If \(u_{\rm c}\) is the climatological field, the prior center is \(u_{\rm c}+\phi^{0.44}(u-u_{\rm c})\). Each batch uses one weighted solve, or three with an outage, projecting onto nonnegative fields after each. Table~\ref{tab:parameters} gives the stopping tolerance for the relative conjugate-gradient residual and the cap on iterations per solve.

The update adds the diagonal precision from the weighted rays. The estimator cross-correlates smoothed log fields every two slots to estimate motion up to 40~m/s, advects the estimated field and its variance, and relaxes the variance toward climatology with the factor \(\phi^{2a}\) for an age of \(a\) slots. Projecting onto the candidate ray gives the mean \(\widehat A_{ij}(t)\). The variance \((\sigma^{\rm pred}_{ij})^2(t)\) adds the residual budget variance to the projected field variance.

\subsection{Selection Policies}
\label{sec:levels}
\begin{table}[!t]
\centering\scriptsize
\caption{Information available for selection. Scans after loss use receive gaps and beam time. Dedicated readings also use receive gaps and beam time}
\label{tab:policies}
\begin{tabular}{@{}ll@{}}
\toprule
Policy & Additional information beyond geometry\\
\midrule
Clear-sky margin & None\\
Own reports & Serving signal deficit or its lower bound\\
RainScout (sharing) & Serving reports across terminals\\
Conditional handover & Candidates measured near link loss\\
Advected radar & Delayed radar scans and rain motion\\
Reports and radar & Shared reports update the radar prior\\
Spread threshold & Sharing and readings triggered by spread\\
Measurement rule & Sharing and readings with positive net value\\
\midrule
Signals known at loss & Exact candidate signals at failure\\
Advance knowledge & Future signals within the slot\\
\bottomrule
\end{tabular}
\end{table}

The working availability probability of candidate \(j\) is
\begin{equation}
 q_{ij}(t)=\Phi\!\left(\frac{B^{\rm hist}_{ij}(t)-\widehat A_{ij}(t)-\gamma}{\sigma^{\rm pred}_{ij}(t)}\right).
 \label{eq:availability-filter}
\end{equation}
We rank candidates with \(q_{ij}\ge p^\star\), falling back to the largest \(q_{ij}\) if none qualifies (Table~\ref{tab:policies}). The own-report policy divides the latest signal deficit or its lower bound, after subtracting the outside-grid offset, by the sum of the serving-ray weights. It multiplies this ratio by the candidate-ray weight sum and by \(\phi^a\) for a report \(a\) slots old. It starts with zero estimated rain loss. The shared-report policy estimates each candidate path using reports from all terminals.

The references with known signals at loss select the highest-ranked candidate above threshold directly. They retain the standard access and recovery times and allow one switch after loss per slot. Advance signal knowledge selects satellites using the full slot's signal sequence and incurs a 50 ms interruption per switch.

\subsection{Dedicated Candidate Measurements}
\label{sec:readings}

A dedicated reading returns quantized \(E_s/N_0\) or an outage at the gap midpoint. With the spread threshold it is about 0.6~s old at first use. The spread threshold opens measurements when predicted attenuation differs enough across eligible candidates,
\begin{equation}
 \max_{j\in\mathcal C_i(t)}\widehat A_{ij}(t)-\min_{j\in\mathcal C_i(t)}\widehat A_{ij}(t)\ge\eta,
 \label{eq:measurement-trigger}
\end{equation}
and then selects up to \(K_{\rm m}\) candidates with the largest scaled operator score minus \(\widehat A_{ij}(t)\).

A reading has little value when one path is clearly preferable. For fixed observation covariance the two-action Gaussian knowledge gradient for linear rewards peaks at a tie~\cite{frazier2008kg}. We therefore plan measurements only if the two highest predicted utilities satisfy \(\mu_1-\mu_2<k_{\rm scr}\sigma_\Delta\), where \(\sigma_\Delta\) is the predicted standard deviation of their difference. For the next-slot shortlist \(\mathcal A\), let \(q_j\) denote the predicted reception probability and \(O_m\) the signal reading or outage on candidate \(m\). We use~\cite{frazier2009correlated}
\begin{equation}
 \Delta q_m=\mathbb E_{O_m\mid\mathcal I}
 [\max_{j\in\mathcal A}q_j(\mathcal I,O_m)]-\max_{j\in\mathcal A}q_j(\mathcal I).
 \label{eq:gain}
\end{equation}
We include quantization noise in the reading variance, scale cross-slot covariance by \(\phi\) and use six Gauss--Legendre nodes on each side of the outage quantile. For a numerical reading we maximize at each node. For an outage we average each action's probability over the tail before maximizing. The net value in service seconds is
\begin{equation}
 V_m = T_{\rm risk}\,\Delta q_m-\tau_{\rm g}\,q_{\rm serv}-\tau_{\rm beam}\,n_m .
 \label{eq:measurement-net}
\end{equation}
Here \(q_{\rm serv}\) is the predicted reception probability on the serving path and \(n_m\) counts current associations with the measured satellite at planning time. The modeled service at risk is
\(T_{\rm risk}=\min\{T,1+15(0.08)+\tau_{\rm g}+\tau_{\rm a}\}\) in seconds, allowing one sample, a full scan and access. Each planned reading reduces the joint covariance by \(cc^\top/v_m\), where \(c\) is its covariance vector and \(v_m\) its noisy variance. Planning holds the means fixed. New reports update the next decision through \eqref{eq:availability-filter}.

\emph{Numerical evaluation.} Let \(j_0\) maximize the current \(q_j\). By iterated expectation,
\begin{equation}
 \Delta q_m=\mathbb E\!\left[\max_{j\in\mathcal A}
 \{q_j(\mathcal I,O_m)-q_{j_0}(\mathcal I,O_m)\}\mid\mathcal I\right].
 \label{eq:centered}
\end{equation}
In \eqref{eq:gain}, small errors in the integrated probability can trigger measurements even if \(j_0\) remains optimal at every node and on the outage branch. Equation~\eqref{eq:centered} gives zero in this case, since the gain of retaining \(j_0\) vanishes pointwise. We call these implementations direct and centered quadrature, respectively. We use direct quadrature unless specified.

\begin{algorithm}[t]
\small
\caption{Plan candidate measurements for slot \(t\)}
\label{alg:probe-batch}
\begin{algorithmic}[1]
\Require Predicted signal and covariance from arrived reports, geometry at \(t,t+1\), and current associations
\Ensure Ordered batch of candidate measurements
\State Rank eligible candidates by scaled operator score minus predicted attenuation.
\If{fewer than two candidates or \(\mu_1-\mu_2\ge k_{\rm scr}\sigma_\Delta\)}
  \State \Return empty batch
\EndIf
\State Shortlist the first eight candidates. Add the serving link if absent.
\State Drop actions that are ineligible at \(t+1\).
\While{an unplanned non-serving candidate has net value above \(10^{-8}\) s}
  \State Append the candidate with highest \(V_m\) in \eqref{eq:measurement-net}.
  \State Update covariance with the planned reading set to its predicted value.
\EndWhile
\State \Return the batch for scheduling, with post-loss scans first.
\end{algorithmic}
\end{algorithm}

\section{Operating Regimes}
\label{sec:regimes}

\begin{figure*}[!t]
 \centering
 \includegraphics[width=\textwidth]{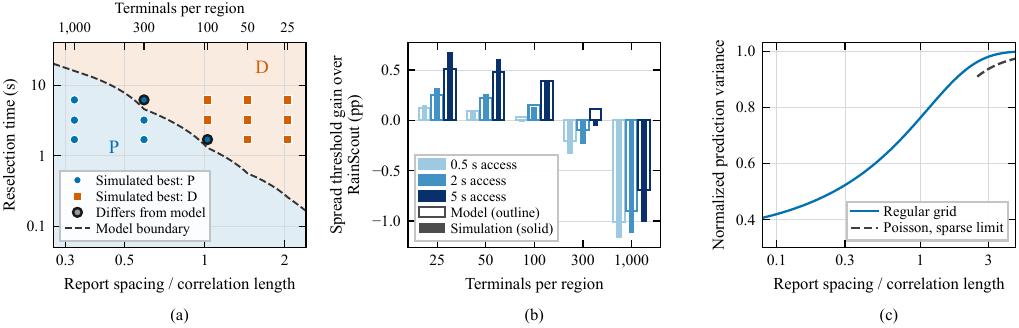}
 \caption{Candidate measurements help most with sparse reports and long reselection times. Panels (a,b) use operator preference. (a) Model regions for shared reports (P) and shared reports plus the spread threshold (D). A marker with a dark outline means the simulation favors the other option. (b) All-terminal availability gain of the spread threshold over shared reports in simulation (solid bars) and in the model (outline bars). (c) Normalized prediction variance rises from the path-specific floor. The dashed curve is the sparse Poisson approximation in \eqref{eq:sparse-ppp}.}
 \label{fig:regimes}
\end{figure*}

We study reception at selection and then model service over a slot. In the slot model the reference \(\mathsf R\) uses own reports. Policy \(\mathsf P\) shares reports and \(\mathsf D\) adds the spread threshold. We evaluate Algorithm~\ref{alg:probe-batch} separately. Appendix~\ref{app:proofs} gives the derivations.

\subsection{Prediction Error From Routine Reports}

Normalize the attenuation residual of each path by its prior standard deviation \(\sigma_0\), and place each path at its rain-height crossing as in \eqref{eq:prior}. With \(N\) reporting terminals in an area \(|\Omega|\), normalizing the report spacing by \(\ell\) gives
\begin{equation}
 x=\frac{\sqrt{|\Omega|/N}}{\ell} .
 \label{eq:x}
\end{equation}
Report \(r\) observes \(Y_r=F(z_r)+\epsilon^{\rm path}_r+\epsilon^{\rm rep}_r\), where \(F\) is a zero-mean Gaussian field with covariance \((1-\zeta)e^{-\|z-z'\|/\ell}\), \(\epsilon^{\rm path}_r\) is the path-specific part with variance \(\zeta\), and \(\epsilon^{\rm rep}_r\) is report noise with variance \(\nu\). We use independent zero-mean Gaussian errors, independent of the field, replacing the overlap term in \eqref{eq:prior} by a diagonal covariance. We take \(0\le\zeta<1\) and \(\zeta+\nu>0\). With \(\Sigma\) the covariance matrix of the reports and \(c\) their covariance with the candidate, the conditional variance of the candidate is the simple-kriging variance~\cite{stein1999spatial}, which also measures the spatial predictability of wireless channels~\cite{malmirchegini2012predictability},
\begin{equation}
 v=1-c^{\top}\Sigma^{-1}c,\qquad
 \Sigma_{rr'}=(1-\zeta)e^{-\|z_r-z_{r'}\|/\ell}+(\zeta+\nu)\mathbf 1_{r=r'}.
 \label{eq:cond-var}
\end{equation}

\begin{proposition}[Dense and sparse reports]
\label{prop:limits}
For reports on an infinite square grid with the candidate at the center of a cell, as \(x\to0\),
\begin{equation}
 v_{\rm grid}(x)=\zeta+\frac{[2\pi(1-\zeta)]^{2/3}(\zeta+\nu)^{1/3}}{3\sqrt3}\,x^{2/3}+o(x^{2/3}),
 \label{eq:dense}
\end{equation}
and as \(x\to\infty\),
\begin{equation}
 1-v_{\rm grid}(x)\sim\frac{4(1-\zeta)^2}{1+\nu}\,e^{-\sqrt2\,x}.
 \label{eq:sparse-grid}
\end{equation}
For reports placed as a Poisson point process (PPP) of the same intensity, the expected variance reduction satisfies
\begin{equation}
 1-\mathbb E[v_{\rm PPP}(x)]\sim\frac{\pi(1-\zeta)^2}{2(1+\nu)\,x^{2}}\quad\text{as } x\to\infty .
 \label{eq:sparse-ppp}
\end{equation}
\end{proposition}

Even at low density, random layouts can place a report near the target (Fig.~\ref{fig:regimes}(c)). Dense reports suppress noise but leave path-specific variation below the crossing height.

Forecast error grows with report age. Exponential decay over the effective fade time \(T_{\rm f}\) gives a report of age \(a\) seconds forecast variance
\begin{equation}
 \mathcal W(v,a)=1-e^{-2a/T_{\rm f}}(1-v).
 \label{eq:age}
\end{equation}
\subsection{Reception on the Selected Link}
\label{sec:contrast}
To quantify the gain at the start of a slot, let two candidate margins be \(\sigma_0(b+X_j)\), where \(b\) here denotes the common mean in units of \(\sigma_0\) and \(X_j\) are standard normal. In the jointly Gaussian model of \eqref{eq:cond-var} with independent path residuals and independent report noise, let \(c_j=\operatorname{Cov}(\mathbf Y,X_j)\) for the vector \(\mathbf Y\) of numerical reports. For reports of common age \(a\) seconds, each \(c_j\) includes the factor \(r_a=e^{-a/T_{\rm f}}\). We take equal prediction variances on the two paths.

\begin{proposition}[Reception gain from shared reports]
\label{prop:contrast}
Let \(h=\tfrac12\|\Sigma^{-1/2}(c_1-c_2)\|\).
Choosing the more reliable link gives a reception gain over a fixed choice of
\begin{equation}
 G_b(h)=\frac{1}{\pi}\int_0^h
 \frac{\exp[-b^2/(2(1-u^2))]}{\sqrt{1-u^2}}\,du.
 \label{eq:contrast}
\end{equation}
At zero mean margin, \(G_0(h)=\arcsin(h)/\pi\).
On the infinite square grid of Proposition~\ref{prop:limits}, take the two cell centers a fixed distance \(s\ell>0\) apart along a grid axis. As \(x\to0\),
\begin{equation}
 G_b(h_\infty)-G_b(h)
 \sim\frac{r_a^2 C G_b'(h_\infty)}{4h_\infty}x^{2/3},
 \label{eq:contrast-rate}
\end{equation}
where \(h_\infty=r_a\sqrt{(1-\zeta)(1-e^{-s})/2}\) and \(C\) is the coefficient of \(x^{2/3}\) in \eqref{eq:dense}.
\end{proposition}

Thus the gain depends on how well the reports separate the two paths. At fixed separation, \eqref{eq:x} gives a gap of order \(N^{-1/3}\) for increasing density in a fixed area. In this limit, halving the remaining gap takes eight times as many reports. For any fixed shortlist the filter in \eqref{eq:availability-filter} gives a probability within \(1-p^\star\) of the maximum. It can differ only if at least two links pass. Since this loss lies in \([0,1-p^\star]\) before and after a reading, the corresponding error in \eqref{eq:gain} is at most \(1-p^\star\) on a common shortlist with exact conditional probabilities.

When the mean margins lie at the decoding threshold, reports help more as the paths separate. For two paths one correlation length apart, we tested four regular grids of 25 to 1,000 reports over a 110~km square. Reports were 7~s old. With \(\ell=10.7\)~km, \(T_{\rm f}=184\)~s, \(\zeta=0.33\) and \(\nu=0.25\), the predicted gains agreed with a million Gaussian trials per grid to within 0.06 percentage points.

\subsection{What Can an Outage Reveal?}
Condition on the reports already available. Let \(Z\) be a standard normal attenuation innovation for a new reading and \(U_j\) the next-slot margin with mean \(m_j\), variance \(s_j^2\) and covariance \(d_j\) with \(Z\). Under joint Gaussianity, reception given \(Z=z\) has probability \(\Phi(L_j(z))\), where
\(L_j(z)=(m_j+d_jz)/\sqrt{s_j^2-d_j^2}\), with \(|d_j|<s_j\).
Write \(I_j(B)=\int_B\Phi(L_j(z))\Phi'(z)\,dz\), with \(\Phi'\) the standard normal density.

\begin{proposition}[Censored measurement]\label{prop:bit}
For a continuous reading below \(u_o\) and an outage flag above it, let \(B_j\subset(-\infty,u_o]\) contain the values where line \(L_j\) is highest, breaking ties by index. Then
\begin{equation}
 \Delta q_m=\sum_j I_j(B_j)+\max_j I_j((u_o,\infty))
 -\max_j\Phi(m_j/s_j).
 \label{eq:bit}
\end{equation}
An outage preserves the value of an exact reading on its tail if and only if one line maximizes \(L_j\) throughout the tail.
\end{proposition}
\emph{Proof.} Below the threshold the choice follows the upper envelope~\cite{frazier2009correlated}. Above it, a single action must serve the entire tail. Its integral equals the integral of the maximum precisely when it attains that maximum almost everywhere, hence everywhere by continuity. Each \(I_j\) is a bivariate Gaussian probability.\hfill\(\blacksquare\)

For candidates at the decoding threshold (\(m_j=0\)), all lines meet at zero. With \(u_o=0\) the sign of \(Z\) alone suffices. Let \(r_-,r_+\) be the extreme correlations of \(Z\) with candidate losses, \(r_j=-d_j/s_j\). Positive \(Z\) favors \(r_-\) and negative \(Z\) favors \(r_+\). Integrating the two half-lines gives the gain
\begin{equation}
 \frac{\arcsin r_+-\arcsin r_-}{2\pi},
 \label{eq:sign}
\end{equation}
since \(\int_0^\infty\Phi(kz)\Phi'(z)dz=1/4+\arctan(k)/(2\pi)\) by rotational symmetry. Thus a common fade can be highly predictable and still convey no selection gain.

\emph{Complementary measurements.}
For a fixed batch \(S\), write \(Y_S\) for its reported outcomes, including outages. Its modeled net gain is
\begin{equation}
 J(S)=T_{\rm risk}\left(\mathbb E\max_j q_j(Y_S)-\max_j q_j\right)
       -\sum_{m\in S}c_m ,
 \label{eq:batch-net}
\end{equation}
where \(c_m=\tau_{\rm g}q_{\rm serv}+\tau_{\rm beam} n_m\).
Consider two independent standard normal innovations \(Z_1,Z_2\).
Each reading gives \(Z_i\) when \(Z_i\leq0\) and an outage otherwise.
One action succeeds independently with probability \(q=1-\epsilon,\ 0<\epsilon<1/4\).
The other succeeds when \(Z_1+Z_2\leq0\).
A numerical reading gives the latter action probability \(\Phi(-Z_i)\), while an outage gives at most \(1/2\).
Since \(\Phi(-Z_i)\) is uniform before censoring, either reading alone increases expected success by
\(\int_q^1(u-q)\,du=\epsilon^2/2\).
Both readings are numerical with probability \(1/4\), in which case the second action succeeds with certainty.
Thus the joint increase is at least \(\epsilon/4\).
With \(\epsilon^2/2<c_i/T_{\rm risk}<\epsilon/8\), either singleton has negative net gain and the pair has positive net gain.
Thus \(J\) need not be submodular. A rule that stops at the first unprofitable step can miss a useful pair.

\subsection{Avoided Losses and Break-Even Boundaries}
Let routine reports have age \(a_{\rm P}\) and a dedicated measurement of the candidate have age \(a_{\rm D}\le a_{\rm P}\) and noise variance \(\nu_{\rm D}\). Propagating the routine prediction to the measurement time and fusing the measurement gives
\begin{equation}
 w_{\rm P}=\mathcal W(v,a_{\rm P}),\qquad
 w_{\rm D}=\mathcal W\!\left(\frac{w_0\,\nu_{\rm D}}{w_0+\nu_{\rm D}},a_{\rm D}\right),
 \label{eq:wpd}
\end{equation}
where \(w_0=\mathcal W(v,a_{\rm P}-a_{\rm D})\) is the routine-report error at the measurement time.
For the full slot we approximate the fraction of losses avoided by treating prediction errors within \(\Gamma\) as timely warnings. With Gaussian errors, the share of losses avoided before reselection is
\begin{equation}
 \rho(w)=\rho_0\left[2\Phi\!\left(\frac{\Gamma}{\sigma_0\sqrt w}\right)-1\right],
 \label{eq:rho}
\end{equation}
where \(\rho_0\) is the share avoidable with perfect information and enough preparation time.

Write \(y=\tau/T_{\rm f}\) for normalized reselection time and \(\Lambda\) for lost availability in percentage points per second. If policy \(\theta\) avoids a share \(\rho_\theta=\rho(w_\theta)\) of this loss and costs \(\Pi_\theta\) points in scans, measurements and early switches relative to own reports, its gain in points is
\begin{equation}
 \Delta\bar\chi_{\mathsf R}=0,\qquad
 \Delta\bar\chi_\theta=\Lambda T_{\rm f}\,y\,\rho_\theta-\Pi_\theta,\quad \theta\in\{\mathsf P,\mathsf D\}.
 \label{eq:net}
\end{equation}

For \(\rho_{\mathsf D}>\rho_{\mathsf P}>0\) and \(\Lambda>0\), the spread threshold beats sharing when
\begin{equation}
 \tau>\frac{\Pi_{\mathsf D}-\Pi_{\mathsf P}}
 {\Lambda(\rho_{\mathsf D}-\rho_{\mathsf P})}.
 \label{eq:breakeven}
\end{equation}
Either policy beats own reports if \(\Lambda\tau\rho_\theta>\Pi_\theta\).
Denser reports reduce \(w_{\mathsf P}\), leaving less for direct measurements to recover. Meanwhile, more terminals share the measured satellite and pay for each reading. Both effects raise the access time needed to justify measurements.

\subsection{Model Validation}\label{sec:regimes-predictions}
We fit \(\rho_0\in[0,1]\) and nonnegative residual costs by weighted least squares on four development events after accounting for beam time. We scale the convective loss rate by the development fraction of terminal time in convection at each density and use the mean scan duration of the comparison sample. For the model comparison, the reference scan charge is estimated from the cost per attempt of shared reports in the same window, set to zero if there are no such attempts. Shared reports avoid scans. Their residual cost fits to zero, giving \(\Pi_{\mathsf P}<0\) at every tested density.

With operator preference the boundary selects the better policy in 13 of 15 settings (Fig.~\ref{fig:regimes}(a)). Measuring in networks of up to a hundred terminals and sharing above that count gets one more case right. The model also predicts the size of the gain to within a third of a percentage point (Fig.~\ref{fig:regimes}(b)). With candidate paths held fixed, denser reporting reduces pooled prediction error, though only half the development storms improve.

\section{Simulation Results}
\label{sec:results}

\subsection{Simulation Setup and Measured Correlation}
\label{sec:setup}

\begin{figure}[!t]
 \centering
 \includegraphics[width=\columnwidth]{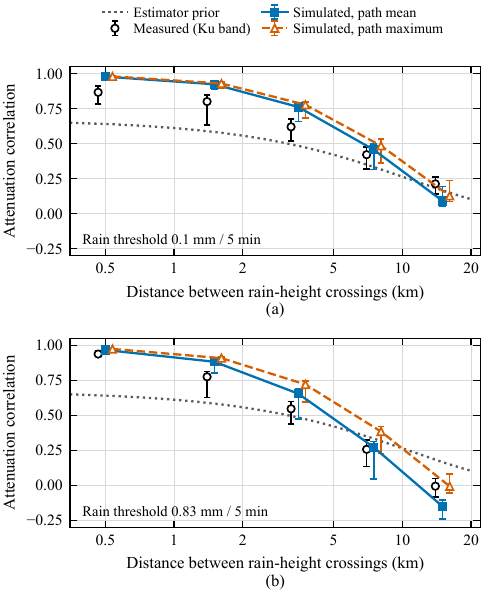}
 \caption{Simulated attenuation is more strongly correlated than measured attenuation at short path separations. The two agree within the intervals at intermediate separations when wet paths are selected by mean rain. Each panel compares measured Ku-band and simulated Ka-band at one rain threshold. Simulated pairs use mean or maximum rain. Bars give event or rain-day intervals. Markers are offset within distance bins.}
 \label{fig:anchor}
\end{figure}

\begin{table}[t]
\centering\scriptsize
\caption{Sharing reports improves convective availability, with a larger gain at slower access. Access study using all 144 test windows in the reference layout}
\label{tab:levels}
\setlength{\tabcolsep}{1.5pt}
\begin{tabular}{@{}lrrrrrrrr@{}}
\toprule
 & \multicolumn{2}{c}{Conv.\ (\%)} & \multicolumn{2}{c}{Conv.\ gain} & \multicolumn{2}{c}{All gain} & \multicolumn{2}{c}{Mb/s} \\
Policy & 0.5 s & 5 s & 0.5 s & 5 s & 0.5 s & 5 s & 0.5 s & 5 s \\
\midrule
Clear-sky margin & 63.14 & 59.21 & -- & -- & -- & -- & 98.34 & 98.23 \\
\shortstack[l]{Clear-sky with signals\\known at loss} & 64.41 & 60.29 & +1.27 & +1.08 & +0.16 & +0.14 & -- & -- \\
Own reports & 63.26 & 59.48 & +0.12 & +0.27 & +0.01 & +0.03 & 98.35 & 98.24 \\
Conditional handover & 63.33 & 60.03 & +0.18 & +0.82 & +0.02 & +0.10 & 98.40 & 98.30 \\
Advected radar & 63.47 & 60.09 & +0.32 & +0.88 & +0.04 & +0.11 & 98.37 & 98.27 \\
\shortstack[l]{RainScout\\(shared reports)} & 64.44 & 62.47 & +1.30 & +3.26 & +0.16 & +0.41 & 98.60 & 98.55 \\
Reports and radar & 64.57 & 62.79 & +1.43 & +3.58 & +0.17 & +0.45 & 98.63 & 98.59 \\
Measurement rule & 64.63 & 63.06 & +1.48 & +3.85 & +0.18 & +0.48 & 98.62 & 98.59 \\
Spread threshold & 64.98 & 64.12 & +1.84 & +4.92 & +0.16 & +0.54 & 98.57 & 98.56 \\
\shortstack[l]{Shared reports with\\signals known at loss} & 65.14 & 63.00 & +2.00 & +3.79 & +0.25 & +0.48 & 98.62 & 98.57 \\
\shortstack[l]{Advance signal\\knowledge} & 66.70 & 66.70 & +3.56 & +7.49 & +0.38 & +0.87 & -- & -- \\
\bottomrule
\end{tabular}
\par\smallskip
\parbox{\columnwidth}{Gains are percentage points over clear-sky margin. All-terminal gains pool the full test sample in the reference layout. Rates average all terminal-seconds before beam sharing. Dashes mark unavailable rates.}
\end{table}

We estimate field statistics from storms in Oklahoma City, Seattle and Miami during 2021--2023 and calibrate noise in the following year. We select four six-hour test storms each in Oklahoma City, Miami and Wichita by rainfall, coverage and convection, with peaks at least three days apart. Table~\ref{tab:parameters} gives the sampling periods and geometry. We use a common Starlink orbit epoch and a Ka-band user downlink as in Kuiper's authorization~\cite{fcc2024kuiperct}.

The access study uses every test window in the population-weighted reference layout~\cite{worldpop}. We score seconds with valid radar frames and finite reference attenuation. Reading rates use the full scheduled duration.

The density study takes up to two windows per event in a fixed hash order among those with at least 30,000 convective terminal-seconds in the reference layout. We weight three population-based and two uniform layouts equally. Convection therefore accounts for more terminal time here than in the access study.

Both studies use clear-sky ranking and standard reselection by default. The model and the comparisons in Section~\ref{sec:budget} use operator preference in one population-based layout on the density sample unless stated otherwise. Policies share weather, orbits, layouts and channel variation. Pointwise 95\% intervals use 10,000 paired storm resamples, keeping each storm's windows and layouts together.

\label{sec:anchor}

To assess path dependence, we use one-minute Ku-band measurements from 215 geostationary links in southern France during August--December 2022~\cite{nebuloni2026opensat}. We place each path at its rain-height crossing~\cite{p839}, correlate attenuation over rainy minutes for nearly parallel pairs within 20~km and resample rain days. With wet paths selected by mean rain along each path, simulated correlations exceed measurements at short separations and agree within the intervals at intermediate separations (Fig.~\ref{fig:anchor}). The short-range excess favors sharing at high densities. We therefore reduce correlation in Section~\ref{sec:ladder}.

\subsection{Practical Selection Rules}
\label{sec:baselines}

\begin{figure}[!t]
 \centering
 \includegraphics[width=\columnwidth]{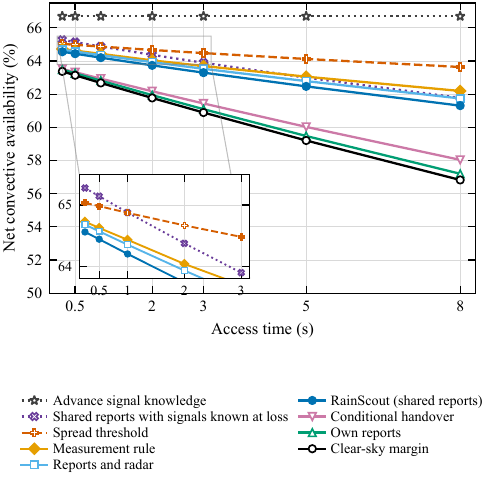}
 \caption{RainScout with shared reports preserves more convective service than clear-sky margin and conditional handover as access lengthens. The spread threshold adds service over shared reports. All curves use the reference layout and clear-sky margin ranking. Table~\ref{tab:levels} also compares advected radar and clear-sky with signals known at loss.}
 \label{fig:access-comparison}
\end{figure}

Identifying a usable link before a fade matters most when access is slow (Fig.~\ref{fig:access-comparison}). With slow access, sharing gains 0.41~pp over all terminal time (Table~\ref{tab:levels}). The larger gain during convection affects about a tenth of the sample.

Sharing beats conditional handover and advected radar in each test storm at both access times in the table. Conditional handover measures two alternatives within 1~dB above \(\gamma\). Radar covers the region but its scans arrive at least three minutes late. Updating this forecast with reports yields the highest convective availability among the policies without dedicated measurements that use current or past observations.

\begin{figure*}[!t]
 \centering
 \includegraphics[width=\textwidth]{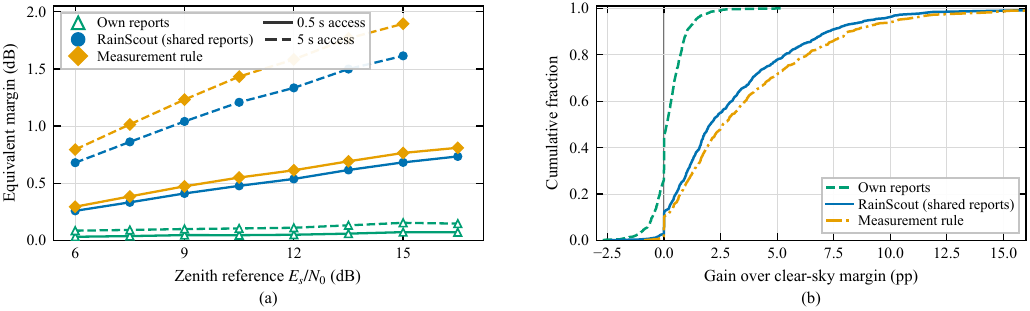}
 \caption{At 5 s of access, shared reports are worth more link margin than own reports and improve service for most terminal--event pairs. (a) Equivalent margin versus zenith reference \(E_s/N_0\). The equivalent margin from own reports stays small at both access times. (b) Distribution of convective availability gains over clear-sky margin at that same access time.}
 \label{fig:margin}
\end{figure*}

At the longer access time in Fig.~\ref{fig:margin}(a), clear-sky selection needs 1.33~dB more zenith margin to match sharing at the reference budget. We interpolate its convective availability curve at the level reached by sharing. Most equally weighted terminal--event pairs with convective time benefit (Fig.~\ref{fig:margin}(b)). Sharing halves reselections after loss. Adding subframe fades~\cite{p1623_a10} changes the gain by less than four percent.

\begin{figure}[!t]
 \centering
 \includegraphics[width=\columnwidth]{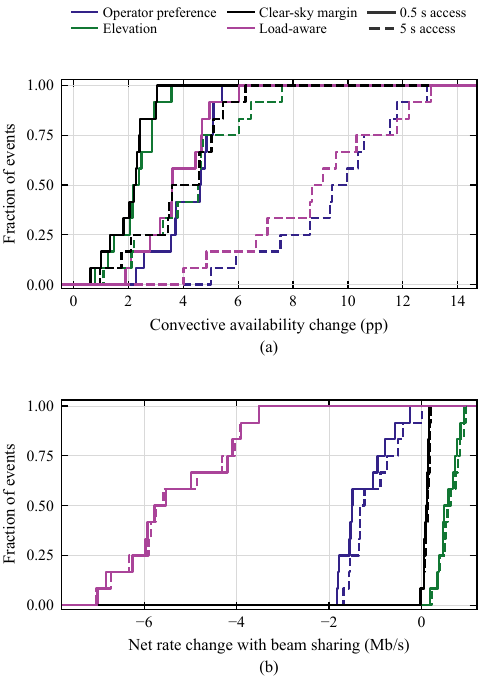}
 \caption{Longer access increases the convective availability gain. With shared beams, operator preference and load-aware ranking lose rate. Each event compares the same ranking with and without filtering for (a) convective availability and (b) net rate per terminal.}
 \label{fig:baselines}
\end{figure}

Under beam sharing, the probability filter reduces net rate with operator preference and load-aware ranking. With elevation ranking at 5 s, it raises both rate and convective availability (Fig.~\ref{fig:baselines}). Table~\ref{tab:levels} gives the all-terminal mean rate before beam sharing.

\subsection{Report Density and Candidate Measurements}
\label{sec:density}
\label{sec:rule}

\begin{table}[!t]
\centering
\caption{Adding outage bounds to kriging helps more than replacing it with the field estimator. The upper rows give the percentage of the shared-report gain over clear-sky margin. The first three use bounds. The lower rows give paired gains in points. Convective time in 144 windows, 95\% event intervals}
\label{tab:interpolation}
\scriptsize
\setlength{\tabcolsep}{3pt}
\begin{tabular}{@{}lcc@{}}
\hline
Method & 0.5~s access & 5~s access\\
\hline
Nearest neighbour & 31 [25, 36] & 36 [31, 40]\\
Inverse distance & 32 [25, 38] & 34 [26, 41]\\
Kriging with bounds & 91 [86, 97] & 95 [91, 99]\\
Kriging without bounds & 54 [49, 58] & 60 [56, 64]\\
\hline
\multicolumn{3}{@{}l}{Adding outage bounds (points)}\\
\quad Nearest neighbour & 0.17 [0.11, 0.23] & 0.44 [0.30, 0.61]\\
\quad Inverse distance & 0.23 [0.18, 0.29] & 0.63 [0.46, 0.79]\\
\quad Kriging & 0.49 [0.37, 0.62] & 1.15 [0.89, 1.44]\\
\multicolumn{3}{@{}l}{Replacing kriging by the field estimator (points)}\\
\quad Both with bounds & 0.11 [0.04, 0.20] & 0.15 [0.03, 0.31]\\
\hline
\end{tabular}
\end{table}

Kriging benefits most from retaining outages. Ignoring them removes the strongest evidence of large losses. We match the first two posterior moments under each outage bound. In every storm at both access times, adding bounds helps more during convection than replacing kriging with the field estimator (Table~\ref{tab:interpolation}). At the longer access time, kriging with bounds retains 95\% of the gain from sharing. Over all terminal time the interval for the additional benefit of field reconstruction includes zero.

\begin{figure}[!t]
 \centering
 \includegraphics[width=\columnwidth]{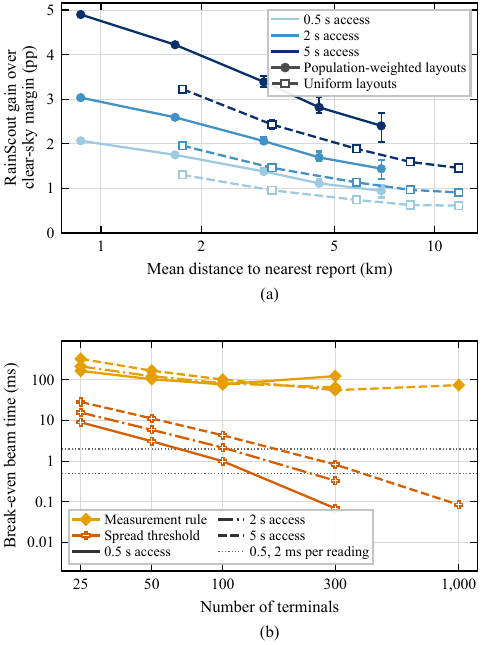}
 \caption{Closer reports raise the gain from sharing. The measurement rule remains worthwhile over a wider range of beam times than the spread threshold. (a) Convective availability gain over clear-sky margin against the mean distance to the nearest report, for population-weighted (solid) and uniform (dashed) layouts. Each point averages the layouts at one terminal count, and bars give their range. (b) Positive break-even times relative to RainScout with shared reports, with fixed decisions and a linear beam charge. Dotted lines show the reference beam time and a 2 ms alternative.}
 \label{fig:density}
\end{figure}

The gain rises as the nearest report gets closer. Population-weighted layouts gain more than uniform layouts at similar distances (Fig.~\ref{fig:density}(a)). The beam time that the spread threshold can justify falls as reports become denser (Fig.~\ref{fig:density}(b)). At the highest density and shorter access times, the measurement rule saves enough post-loss scans to reduce the beam charge below that of sharing. Its gain then increases with the charge, so there is no positive break-even point. The threshold loses service even with free beam time.

\begin{table}[!t]
\centering\scriptsize
\caption{The rule improves on sharing in all 15 settings. The threshold loses service at 1,000 terminals. All-terminal gains in points, clear-sky ranking, five equally weighted layouts and 19 windows selected for convection}
\label{tab:density_rules}
\setlength{\tabcolsep}{2.5pt}
\begin{tabular}{@{}lrrrrrrrr@{}}
\toprule
&\multicolumn{6}{c}{Over shared reports}&\multicolumn{2}{c}{Over clear-sky margin}\\
\cmidrule(lr){2-7}\cmidrule(l){8-9}
&\multicolumn{2}{c}{0.5 s}&\multicolumn{2}{c}{2 s}&\multicolumn{2}{c}{5 s}&\multicolumn{2}{c}{5 s}\\
Terminals & Rule & Thr. & Rule & Thr. & Rule & Thr. & RainScout & Advance \\
\midrule
25 & +0.089 & +0.229 & +0.147 & +0.406 & +0.296 & +0.747 & +0.821 & +2.633 \\
50 & +0.070 & +0.145 & +0.120 & +0.302 & +0.231 & +0.598 & +0.939 & +2.548 \\
100 & +0.060 & +0.059 & +0.103 & +0.197 & +0.198 & +0.452 & +1.124 & +2.607 \\
300 & +0.033 & -0.163 & +0.058 & -0.064 & +0.115 & +0.122 & +1.418 & +2.722 \\
1,000 & +0.016 & -0.709 & +0.026 & -0.646 & +0.055 & -0.532 & +1.700 & +2.954 \\
\bottomrule
\end{tabular}
\end{table}

\begin{figure}[!t]
 \centering
 \includegraphics[width=\columnwidth]{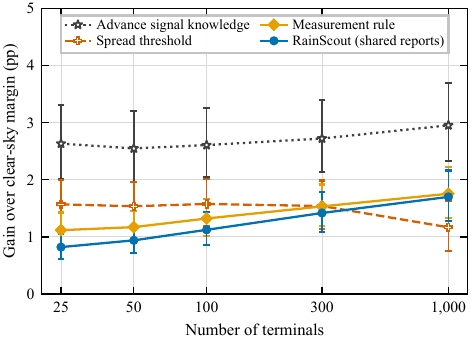}
 \caption{Sharing gains service as reports become denser, while the spread threshold's gain falls at the highest density. All-terminal gains over clear-sky margin at 5~s access in the five-layout density study. Bars give paired storm intervals.}
 \label{fig:rule}
\end{figure}

At the highest density the spread threshold trails sharing but still beats clear-sky margin (Fig.~\ref{fig:rule}). With one setting, the measurement rule improves on sharing throughout Table~\ref{tab:density_rules}. All pointwise 95\% event intervals exclude zero. The threshold leads the rule in nine settings. The density study places more weight on convection, where sharing helps most.

\subsection{Measuring under a Resource Budget}
\label{sec:budget}

The spread threshold gains more availability when it can measure freely. In the clear-sky access study at the longer access time in Table~\ref{tab:levels}, it takes about 48 times as many readings as Algorithm~\ref{alg:probe-batch}. At the rule's expected reading count, even allocating threshold use to the most favorable half hours in hindsight leaves a service gap in favor of the rule.

We next constrain both receive gaps and beam time, including scans after loss. For each density and access time we tune the spread threshold and its reading cap on four development windows to maximize net availability. In window \(w\), option \(j\) uses sharing alone, the fixed threshold or the tuned threshold. Let \(s_{wj}\) denote delivered service and \(\mathbf c_{wj}\) the two costs in terminal-seconds. For the rule's cost vector \(\mathbf B\) we solve

\begin{equation}
 \max_{\pi_w\in\Delta_3}\sum_{w,j}\pi_{wj}s_{wj}
 \quad\text{s.t.}\quad\sum_{w,j}\pi_{wj}\mathbf c_{wj}\le \xi\mathbf B ,
 \label{eq:mix}
\end{equation}
where \(\Delta_3\) is the probability simplex. This benchmark randomizes over complete window trajectories with known outcomes. At \(\xi=1\) the rule leads in all 15 settings by 0.010 to 0.241~pp. At low density the receive limit alone gives the same optimum. As more users share each satellite, beam time becomes binding.

\begin{table}[!t]
\centering\footnotesize
\caption{The rule beats the tuned threshold only under the request limit. Gains over sharing with operator preference, 100 terminals and 5~s access. Proactive readings per terminal-hour}
\label{tab:budgets}
\begin{tabular}{@{}lrrrr@{}}\toprule
&\multicolumn{2}{c}{Unrestricted}&\multicolumn{2}{c}{20 requests per slot}\\
Policy & Gain (pp) & Readings & Gain (pp) & Readings\\\midrule
Measurement rule & 0.166 & 50.9 & 0.139 & 34.9\\
Tuned threshold & 0.397 & 504.0 & 0.099 & 46.6\\\midrule
\multicolumn{5}{@{}l}{Paired gain at the limit (pp) \(\quad0.040\ [0.012,0.066]\)}\\
\bottomrule
\end{tabular}
\end{table}

Table~\ref{tab:budgets} shows how the request limit reverses the ranking in one layout over 19 windows from ten storms. Without a limit the tuned threshold leads in every storm, but its rate before beam sharing is 0.76~Mb/s lower. At the rule's receive and beam budgets the best mixture gains just 0.026~pp. When scaled together, the budgets must rise by about a third to match the rule.

We then reran both policies with a common network limit close to the rule's average demand. The rule serves the most valuable next request across terminals. The threshold keeps its unrestricted development setting (10~dB, four readings per terminal) and cycles through terminals in decreasing order of spread. Post-loss scans take priority. The rule now leads in eight storms and delivers 1.45 more seconds per terminal-hour with a quarter fewer readings. Table~\ref{tab:budgets} gives the paired interval.

\subsection{Selection of Individual Measurements}
Pairing the first reading with one more candidate recovers nearly all the predicted gain. We sampled decisions equally across four development storms with the unrestricted rule of Table~\ref{tab:budgets}. 

We sampled 128 decisions per storm with at least two eligible candidates and maximum predicted success in \([0.05,0.99)\). We scored all 15,752 subsets of up to two readings under \eqref{eq:batch-net}, integrating over censored intervals before maximizing over actions. Doubling the quadrature order from 48 to 96 per coordinate changed the mean maximum by less than 0.001~ms.

Direct quadrature often requests a reading when the integral in \eqref{eq:bit} favors stopping. Centering reduces disagreements with the exact single-reading decision from 164 to four. The two calculations use the same nodes.

\begin{table}[t]
\centering
\caption{Searching for a partner for the first reading recovers 98.2\% of the exhaustive gain. Mean predicted service gain per decision and total readings in 512 decisions}
\label{tab:batch-net}
\scriptsize
\setlength{\tabcolsep}{3.3pt}
\begin{tabular}{lrrr}
\hline
 & \multicolumn{2}{c}{Gain (ms)} & Readings\\
Policy & Cap 1 & Cap 2 & at cap 2\\
\hline
Candidate rank, matched counts & 4.29 & 7.16 & 325\\
Largest \(q_j(1-q_j)\), matched counts & 6.69 & 10.85 & 325\\
Direct quadrature & 16.37 & 19.04 & 515\\
Centered quadrature & 17.48 & 20.53 & 325\\
Best partner for the first reading & 17.48 & 22.09 & 380\\
Exhaustive search & 17.49 & 22.49 & 389\\
\hline
\end{tabular}
\end{table}

\begin{table*}[!t]
\centering\footnotesize
\caption{At 5~s access, RainScout beats known-at-loss during convection in the radar-driven field but falls behind as path dependence weakens. Spread threshold gains are over RainScout. Known-at-loss denotes clear-sky with signals known at loss. Brackets give paired event intervals}
\label{tab:decorr}
\setlength{\tabcolsep}{1.8pt}
\begin{tabular}{@{}lrrrrrrrrrr@{}}
\toprule
 & \multicolumn{5}{c}{0.5 s access} & \multicolumn{5}{c}{5 s access} \\
Rain field (\(\lambda\)) & \shortstack{Clear-sky\\{}margin\\{}(\%)} & \shortstack{RainScout\\{}vs.\ clear-sky\\{}(pp)} & \shortstack{RainScout\\{}vs.\ known-\\{}at-loss (pp)} & \shortstack{Spread\\{}threshold\\{}(pp)} & \shortstack{Advance signal\\{}knowledge\\{}(\%)} & \shortstack{Clear-sky\\{}margin\\{}(\%)} & \shortstack{RainScout\\{}vs.\ clear-sky\\{}(pp)} & \shortstack{RainScout\\{}vs.\ known-\\{}at-loss (pp)} & \shortstack{Spread\\{}threshold\\{}(pp)} & \shortstack{Advance signal\\{}knowledge\\{}(\%)} \\
\midrule
Radar-driven (0) & 63.1 & \shortstack{$+1.30$\\[-1pt]\scriptsize $[+0.97,+1.66]$} & \shortstack{$+0.03$\\[-1pt]\scriptsize $[-0.06,+0.14]$} & +0.54 & 66.7 & 59.2 & \shortstack{$+3.26$\\[-1pt]\scriptsize $[+2.47,+4.13]$} & \shortstack{$+2.18$\\[-1pt]\scriptsize $[+1.61,+2.80]$} & +1.65 & 66.7 \\
0.10 & 74.6 & \shortstack{$+0.79$\\[-1pt]\scriptsize $[+0.59,+1.01]$} & \shortstack{$-2.55$\\[-1pt]\scriptsize $[-2.90,-2.13]$} & +2.12 & 84.0 & 66.3 & \shortstack{$+2.07$\\[-1pt]\scriptsize $[+1.56,+2.61]$} & \shortstack{$-0.62$\\[-1pt]\scriptsize $[-1.13,-0.03]$} & +5.03 & 84.0 \\
0.20 & 80.1 & \shortstack{$+0.55$\\[-1pt]\scriptsize $[+0.43,+0.69]$} & \shortstack{$-3.50$\\[-1pt]\scriptsize $[-3.94,-2.95]$} & +2.54 & 91.3 & 69.8 & \shortstack{$+1.52$\\[-1pt]\scriptsize $[+1.22,+1.84]$} & \shortstack{$-1.76$\\[-1pt]\scriptsize $[-2.20,-1.22]$} & +5.99 & 91.3 \\
\bottomrule
\end{tabular}
\end{table*}

\begin{table}[!t]
\centering\footnotesize
\caption{With fast repeated reselection, sharing gains convective availability in both fields. Gains are smaller in the weaker-dependence field. Paired intervals are in points}
 \label{tab:fast-memory}
 \setlength{\tabcolsep}{3.8pt}
 \begin{tabular}{@{}lccc@{}}
 \toprule
 Path dependence & Access (s) & \shortstack{vs.\ clear-sky\\margin} & \shortstack{vs.\ own\\reports} \\
 \midrule
Radar-driven & 0.5 & \shortstack{\(+1.11\)\\[-1pt]\([+0.96,\,+1.25]\)} & \shortstack{\(+0.62\)\\[-1pt]\([+0.48,\,+0.77]\)} \\
& 2 & \shortstack{\(+1.88\)\\[-1pt]\([+1.58,\,+2.17]\)} & \shortstack{\(+1.30\)\\[-1pt]\([+0.99,\,+1.64]\)} \\
& 5 & \shortstack{\(+3.33\)\\[-1pt]\([+2.72,\,+3.96]\)} & \shortstack{\(+2.60\)\\[-1pt]\([+1.95,\,+3.32]\)} \\
\shortstack[l]{Weaker dependence\\\(\lambda=0.10\)} & 0.5 & \shortstack{\(+0.47\)\\[-1pt]\([+0.40,\,+0.54]\)} & \shortstack{\(+0.25\)\\[-1pt]\([+0.17,\,+0.33]\)} \\
& 2 & \shortstack{\(+0.57\)\\[-1pt]\([+0.40,\,+0.74]\)} & \shortstack{\(+0.35\)\\[-1pt]\([+0.15,\,+0.55]\)} \\
& 5 & \shortstack{\(+0.68\)\\[-1pt]\([+0.27,\,+1.10]\)} & \shortstack{\(+0.49\)\\[-1pt]\([+0.03,\,+0.96]\)} \\
 \bottomrule
 \end{tabular}
\end{table}

Table~\ref{tab:batch-net} averages predicted net service over all decisions, including skips. Both ranked controls match the centered rule's reading count in each decision and pay the costs of the satellites they measure. Even optimizing where to stop along the uncertainty ranking leaves a gap to the centered rule.

When the centered rule selects a first reading, we compare stopping, taking that reading alone and pairing it with each remaining candidate. This tests about an eighth of the pairs. Some pairs gained service even when each reading alone lost service.

\emph{Effect on delivered service.}
Changing only the quadrature in the unrestricted network experiment reduces proactive readings by about a quarter. Including post-loss scans, total receive gap time falls by just 1.65\%. Service falls by 0.60~s per terminal-hour (paired 95\% interval for the change, \([-0.032,-0.002]\)~pp). The one-step objective omits later uses of each report in the shared field estimate.

\subsection{Ideal References and Reselection after Loss}
\label{sec:ladder}

\begin{figure}[!t]
 \centering
 \includegraphics[width=\columnwidth]{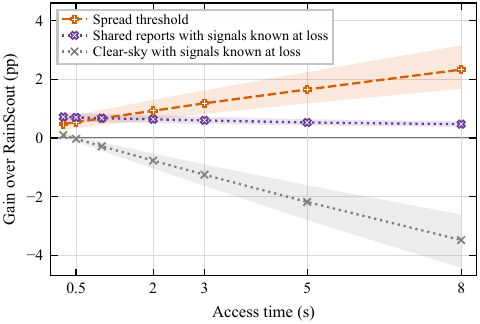}
 \caption{As access takes longer, RainScout with shared reports outperforms clear-sky with signals known at loss. The spread threshold also overtakes shared reports with signals known at loss. Points give changes in convective availability relative to shared reports. Shading gives paired event intervals.}
 \label{fig:ladder}
\end{figure}

With fast access, sharing nearly matches clear-sky selection with exact signals at loss (Fig.~\ref{fig:ladder}). Sharing takes the lead once access takes about a second. With longer access, proactive measurements can even beat sharing with exact signals at loss because the terminal can act before failure.

Fast single reselection stops at the first usable candidate. Even with the shortest tested access time, sharing gains 0.68~pp over own reports during convection.

To weaken path dependence, we convert slant-path rain losses above 0.05~dB within each window to normal scores. We mix in a path-specific Gaussian component with variance fraction \(\lambda\) and correlation over the fade time, then map back to the same marginal attenuation distribution. For Table~\ref{tab:decorr} we use the full access sample. We average two realizations at the smaller nonzero variance fraction and use one at the larger fraction. At the smaller fraction most short-range correlations for nearly parallel paths fall within the measured Ku-band intervals. The shortest heavy-rain bin falls below them.

With weaker dependence, more alternatives remain usable in deep fades. Clear-sky selection with signals known at loss now beats sharing at both access times. At the smaller perturbation both measurement policies still improve on sharing with slow access. With fast repeated reselection, the gain over own reports at the longest access time falls to 0.49~pp (Table~\ref{tab:fast-memory}). Simultaneous fade measurements on alternative LEO paths would help resolve this uncertainty.

\subsection{Complexity, Signalling Overhead and Implementation}
\label{sec:implementation}

With discrete cosine transforms, each conjugate-gradient iteration costs \(\mathcal O(N_{\rm grid}\log N_{\rm grid}+N N_{\rm ray})\) for \(N_{\rm grid}\) cells, \(N\) reports and \(N_{\rm ray}\) cells per ray. After forming the covariance, planning on \(L\le9\) paths costs \(\mathcal O(L^3)\) per screened terminal at fixed quadrature order.

Planning dominates computation. With precomputed geometry at the highest density, field estimation, projection and planning together took under a second per slot on one CPU thread. Routine reports require under three bits per second per terminal before headers. In the access study the rule adds much less signalling than the spread threshold because it requests fewer readings.

\section{Conclusion}
\label{sec:conclusion}

The useful part of a shared report is how differently it changes the prospects of competing paths. Retaining outage bounds gives a simple way to exploit this difference. Direct measurements are most valuable when reports are sparse and access is slow. With ample measurement time, a spread threshold can deliver more service. Under tight budgets, the network benefits from reserving readings for close decisions. Capacity also matters. Two rankings lose rate under beam sharing even as availability improves. Field measurements of joint fades and rain-induced antenna noise~\cite{p618} would help translate these gains to deployed systems.

\appendices
\section{Proofs of the Prediction and Selection Results}
\label{app:proofs}

In units of \(\ell\) and \(\sigma_0^2\), the field prediction error has variance \(v-\zeta\) by independence of the path residual.

\emph{Dense grid.} On an infinite grid of spacing \(x\), the reports are samples of \(F\) plus white noise with spectral density \(\Psi=(\zeta+\nu)x^2\), and the kernel \((1-\zeta)e^{-\|z\|}\) has the spectrum \(\mathcal P_F(\kappa)=2\pi(1-\zeta)(1+\|\kappa\|^2)^{-3/2}\). Within the first Brillouin zone the Wiener predictor leaves the error spectrum \(\mathcal P_F\Psi/(\mathcal P_F+\Psi)\); aliasing and the spectrum beyond the zone contribute \(O(x)\). As \(x\to0\) the integral is dominated by \(\|\kappa\|\) of order \(\Psi^{-1/3}\), where \(\mathcal P_F(\kappa)\simeq \Xi\|\kappa\|^{-3}\) with \(\Xi=2\pi(1-\zeta)\). With \(\|\kappa\|=(\Xi/\Psi)^{1/3}s\),
\begin{equation*}
 v-\zeta=\frac{\Xi^{2/3}\Psi^{1/3}}{2\pi}\!\int_0^\infty\!\!\frac{s\,ds}{1+s^3}+o(x^{2/3})=\frac{\Xi^{2/3}\Psi^{1/3}}{3\sqrt3}+o(x^{2/3}),
\end{equation*}
which gives \eqref{eq:dense}.

\emph{Sparse grid.} The four nearest reports are at distance \(x/\sqrt2\), so each has covariance \((1-\zeta)e^{-x/\sqrt2}\) with the candidate, and all others are at least \(\sqrt{5/2}\,x\) away. Since the off-diagonal entries of \(\Sigma\) are \(O(e^{-x})\), \(\Sigma^{-1}=(1+\nu)^{-1}I+O(e^{-x})\), and \(c^\top\Sigma^{-1}c=4(1-\zeta)^2e^{-\sqrt2x}/(1+\nu)\,[1+o(1)]\), which is \eqref{eq:sparse-grid}.

\emph{Sparse Poisson layout.} In a finite disc write \(\Sigma=D I+B\), \(D=1+\nu\), where \(B\) has zero diagonal. The identity
\[
 \Sigma^{-1}=D^{-1}I-D^{-2}B+D^{-2}B\Sigma^{-1}B
\]
isolates the single-report terms. With intensity \(\lambda_r=x^{-2}\), the expected sums \(c^\top Bc\) and \(\|Bc\|^2\) are respectively \(O(\lambda_r^2)\) and \(O(\lambda_r^2+\lambda_r^3)\). Indeed their products involve two or three distinct Poisson points, each integrated with intensity \(\lambda_r\), and the exponential kernels are integrable uniformly in disc radius. Since \(\Sigma\succeq(\zeta+\nu)I\), the correction is \(O(\lambda_r^2)\). Increasing the disc to the plane leaves the leading term
\(\lambda_r(1-\zeta)^2D^{-1}\int_0^\infty 2\pi t e^{-2t}\,dt\), giving \eqref{eq:sparse-ppp}.

\emph{Proposition~\ref{prop:contrast}.} Let \(M_j=\mathbb E[X_j\mid\mathbf Y]\).
Since \(\operatorname{Var}(M_1)=\operatorname{Var}(M_2)\), \(Z=(M_1-M_2)/(2h)\) has unit variance and \(\operatorname{Cov}(X_1,Z)=h\) for \(h>0\). The larger \(q\) selects link 1 when \(Z>0\). By symmetry its overall reception probability is
\[
 2\int_{-b}^{\infty}\Phi'\!(t)
 \Phi\!\left(ht/\sqrt{1-h^2}\right)dt.
\]
At \(h=0\) both probabilities coincide and reception averages \(\Phi(b)\). Differentiation in \(h\) gives the integrand in \eqref{eq:contrast}.

For the two grid centers the covariance of the simultaneous field prediction errors is \(o(x^{2/3})\). Indeed, the error integral in the dense-grid proof acquires a Fourier phase at separation \(s\). After scaling, the kernel converges in \(L^1(\mathbb R^2)\) by domination by \(1/(1+\|u\|^3)\), and the phase frequency \(s(\Xi/\Psi)^{1/3}\) diverges. The Riemann--Lebesgue lemma gives the claim, with the same \(O(x)\) aliasing error. Hence
\(h^2=h_\infty^2-r_a^2 C x^{2/3}/2+o(x^{2/3})\).
A first-order expansion gives \eqref{eq:contrast-rate}.

\end{document}